\documentclass[12pt]{article}
\usepackage[utf8]{inputenc}
\usepackage{subfig}
\usepackage{tikz}  
\usetikzlibrary{shapes,arrows}

\usepackage{setspace}
\usepackage[graphicx]{realboxes}
\usepackage{adjustbox}
\usepackage{multirow,array}
\usepackage{natbib}
\usepackage{bm}
\usepackage{bbm}

\newcolumntype{P}[1]{>{\centering\arraybackslash}p{#1}}

\usepackage{blindtext}
\usepackage{fancyhdr}
\usepackage{makecell}
\usepackage{tabularx}

\usepackage[margin=1in]{geometry}

\newcolumntype{L}[1]{>{\raggedright\arraybackslash}p{#1}}
\newcolumntype{X}{>{\raggedright\arraybackslash}X}

\usepackage[utf8]{inputenc} 
\usepackage[T1]{fontenc}    
\usepackage{hyperref}

\hypersetup{
  colorlinks=true,
  linkcolor={gray},
  citecolor={gray},
  urlcolor={gray}
}

\usepackage{url}            
\usepackage{booktabs}       
\usepackage{amsfonts}       
\usepackage{nicefrac}       
\usepackage{microtype}      
\usepackage{graphicx}
\usepackage{amsmath}
\usepackage{booktabs}
\usepackage{verbatim}
\usepackage{mathtools}

\usepackage{color}

\begin{document}

\fancyhead[L]{hi}
\fancyhead[R]{\today}

\title{The Developing Landscape of Sports Analytics Pedagogy in Higher Education} 

\author{Amanda Glazer$^1$, Scott Powers$^2$, Ronald Yurko$^3$\thanks{All three authors contributed equally to this work.}}
\date{%
    \normalsize
    $^1$ Department of Statistics \& Data Science, The University of Texas at Austin \\
    $^2$ Department of Sport Management, Rice University\\
    $^3$ Department of Statistics \& Data Science, Carnegie Mellon University\\
}

\maketitle

\begin{abstract}

Sports analytics courses and degree programs have grown rapidly over the past decade, driven by demand for data science talent across the sports industry. Despite this growth, sports analytics has received little attention as a pedagogical subject. In this paper, we provide an introduction to sports analytics pedagogy for college and university instructors. First, we give an overview of sports analytics as a discipline and its history within statistics. We then present results from a survey of instructors covering 38 sports analytics courses across 31 institutions. Our survey reveals a rapidly developing landscape: almost a third of courses were offered for the first time within the past year, and courses vary widely in their departments, prerequisites, content, and structure. Most courses focus on answering meaningful sports questions, and nearly all use projects to assess student learning. The most common challenge reported was students' varying levels of statistical and programming background. Drawing on our teaching experiences, we offer recommendations for addressing these challenges and highlight publicly available datasets and teaching resources. We conclude by arguing how sports analytics offers an engaging pathway into statistics and data science for all students, not only those pursuing careers in sports.
\end{abstract}

\section{Introduction}
\label{sec:intro}

Sports and statistics have long been intertwined. As early as the mid-nineteenth century, Henry Chadwick adapted the cricket box score to baseball \citep{pesca2009boxscore}, giving American newspaper readers a numerical summary of a game they had not attended, allowing statistics to tell the story of the game. A century later, military operations researchers focused on sports in their spare time, publishing influential work on platoon advantage and optimal football strategy in the 1950s \citep{mottley1954application, lindsey1959tatistical}. By the 1970s, baseball batting averages had become a canonical teaching example for empirical Bayes estimation \citep{efron1975data}, demonstrating how sports data could illustrate fundamental ideas in statistical theory. And in the early 2000s, \textit{Moneyball} \citep{lewis2004moneyball} brought widespread public attention to the value of statistical thinking in building a winning sports team. Today, nearly every professional sports franchise employs a dedicated analytics staff, with the pipeline to fill these roles increasingly coming from universities. One of the authors maintains a manually curated sport analytics job board that has recorded 1,430 job postings in sport analytics between 2024 and 2026 \citep{powers2026field}. To meet this demand, sports analytics courses and degree programs have grown rapidly over recent years.

Despite this growth, sports analytics has received comparatively little attention as a pedagogical subject. Beyond preparing students for careers in an expanding industry, sports analytics offers an engaging way to teach statistics and data science more broadly. Detailed, publicly-available sports data motivate complex statistical topics and provide practice working with messy real-world datasets, giving students opportunities to develop original research questions, communicate their findings to a wide audience, and build intuition for when various statistical methods are most appropriate. These benefits of teaching sports analytics overlap with the goals and recommendations of the 2016 Guidelines for Assessment and Instruction in
Statistics Education (GAISE) College Report endorsed by the American Statistical Association \citep{carver2016guidelines}. These courses can take on a number of different structures depending on their goals and audience.

The academic literature on sports analytics pedagogy is sparse, though growing.
Most relevant to our current study, \citet{havstad2024investigation} explored how sports analytics and general statistics courses differ in their methods and pedagogy, through interviews with sports analytics experts and an analysis of three online sports analytics courses offered through the University of Michigan. They conclude with a proposal for a sports analytics course at California Polytechnic State University, San Luis Obispo (which has since been developed and is currently taught annually). 
Other work has used case studies to examine the benefits of incorporating sports analytics projects into undergraduate courses, including machine learning \citep{zhao2025enhancing} and introductory statistics and data science \citep{albert2002, wathen2019using, sharef2020basketball}.
A separate thread of the literature has focused on the 
importance of teaching quantitative methods to sport management students \citep{barneva2019teaching, wanless2021sport, pifer2023applications, baker2023teaching, congelio2024integrating}.
Altogether, this work highlights the growing recognition that sports analytics has pedagogical value across a range of educational contexts, yet no study has systematically characterized the landscape of sports analytics courses as they are currently taught across universities. This paper aims to fill that gap.

In this paper, we provide an overview of sports analytics as a pedagogical subject for all college and university instructors. The objectives and contributions of this paper are to:
\begin{enumerate}
    \item Provide an accessible overview of sports analytics as a discipline for educators;
    \item Characterize the current landscape of sports analytics courses (including common structures, content, and challenges) 
    \item Introduce a publicly available repository of syllabi and course materials from existing sports analytics courses (\url{https://ryurko.github.io/sports-analytics-pedagogy/}), which instructors can draw on directly when developing or revising their own courses;
    \item Share recommendations and key principles for designing and teaching such a course.
\end{enumerate}

We begin in Section~\ref{sec:sa-overview} with a brief historical overview of the role of statistics in sports, and then outline distinctions from other fields to clarify what we mean by sports analytics. To understand the current landscape of sports analytics courses, we conducted a survey of instructors currently teaching sports analytics in higher education. In Section \ref{sec:survey}, we present findings on the common content, structures, and challenges that emerged across these courses. In Section~\ref{sec:lessons}, we present detailed recommendations and resources for educators teaching a course in sports analytics. Finally, we conclude with a discussion of sports analytics pedagogy in Section~\ref{sec:discussion} and encourage other educators and institutions to consider the benefits of teaching a sports analytics course.

\section{What is sports analytics?}
\label{sec:sa-overview}

By \textit{sports analytics}, we mean:
\begin{quote}
    \textit{the quantitative analysis of in-game sports data for measuring, predicting, and improving team and individual performance in competitions.}
\end{quote}
Fundamentally, it is about understanding how to win more games. For professional sports teams, the primary applications are player evaluation, player development, and in-game strategy. A distinguishing feature of sports analytics is that the outcomes of interest can typically be measured in units of wins or points, which are strongly tied to wins. The rules of competition, and how to win the competition, are paramount to sports analytics.

\subsection{Statistics in sports}
\label{sec:stats-in-sports}

  Historically, the roots of sports analytics reach deeply into statistics and related disciplines. The earliest academic publications came from operations research,  with \citet{mottley1954application} arguing that football and basketball coaches could improve their strategies by analyzing data from play outcomes, \citet{lindsey1959tatistical} analyzing the platoon advantage in baseball, and \citet{lindsey1963investigation} presenting the first baseball run expectancy matrix and illustrating how it could inform team strategies. Within statistics, \citet{reep1968skill} documented that the distribution of passes per possession in soccer closely followed a negative binomial distribution, and \citet{efron1977stein} demonstrated how shrinkage estimation (via the James-Stein estimator) could improve predictions of player batting averages in baseball.

  Sports analytics owes much of its growth to contributions from outside academia. Bill James famously did much of his baseball writing \citep{james1985bill} while working night shifts as a security guard. Among James' contributions were the `Runs Created' formula for linking individual batter performance to team run scoring and the Pythagorean formula for linking team run scoring to winning percentage. These writings influenced Billy Beane, who influenced the rest of the sporting world during his time as the Oakland Athletics' general manager, as chronicled in \textit{Moneyball} \citep{lewis2004moneyball}. While James lacked formal statistical training, he excelled at asking good research questions and communicating his findings to a broad audience.

  Meanwhile, statisticians' fascination with sports continued to grow. The American Statistical Association founded its Section on Statistics in Sports in 1992. \citet{dixon1997modelling} proposed a specialized bivariate Poisson model for the distribution of soccer match scores. 
  \citet{berry1999bridging} designed a method to compare player performance across time and estimate the effect of aging on performance.
  \citet{glickman1999parameter} developed an algorithm for estimating a dynamic paired comparison model of large competitor groups, with applications to chess and tennis, building on \citet{bradley1952rank} and \citet{elo1978rating}. The \textit{Journal of Quantitative Analysis in Sports}, the first journal dedicated to statistics in sports, published its first volume in 2005. The inaugural New England Symposium on Statistics in Sports and the first MIT Sloan Sports Analytics Conference both came in 2007.

  For most of the history of sports analytics, data came from manual recording by human observers. One of the earliest ways people consumed sports data was through box scores, which summarize a game with several counting statistics and were popularized in the United States by Henry Chadwick, who adapted them from cricket scorecards \citep{pesca2009boxscore}. Beginning in the late twentieth century, companies such as STATS Inc. and Opta employed trained observers to log play-by-play and event data, and volunteer efforts such as Retrosheet digitized historical baseball games. The role of data in sports expanded when leagues invested in computer vision to generate data on a scale that surpassed what human observers could record. In 2006, Major League Baseball (MLB) unintentionally exposed PITCHf/x pitch-tracking data to the public through an API that did not require authentication. Recognizing the need for specialized skills to leverage these data, professional sports teams ramped up their hiring of data scientists to build out large research and development departments. In 2018, the National Football League (NFL) debuted the Big Data Bowl, providing player tracking data and prize money for what has become the largest annual research competition in sports analytics \citep{lopez2024nfl}. The more complex data attracted the attention of computer scientists and increased the importance of machine learning methods. For example, \citet{decroos2019actions} used a gradient boosting model to evaluate soccer players based on event data, and \citet{fernandez2018wide} combined a parametric pitch control model with a neural network for pitch value to quantify space creation in soccer using tracking data.




\subsection{Modern sports analytics methods}
\label{sec:modern-sports-analytics}

  One of the most important challenges for professional sports teams is the projection of player performance. Teams regularly commit hundreds of millions of dollars on long-term contracts in free agency despite significant uncertainty about how the player will perform. Outcomes of player entry drafts can swing the fortunes of franchises, and player evaluation is critical for trade decisions. Decision-makers need to combine noisy information from different sources, including the subjective opinion of expert scouts. The problem lends itself well to Bayesian modeling, and in recent years many teams have migrated their projection systems to Bayesian frameworks and advertised job postings preferring candidates with Bayesian expertise.

  Sports boast increasingly rich datasets thanks to their controlled environments and technological advancements. Center-of-mass player- and ball-tracking data have enabled more granular measurements of player actions in baseball \citep{swartz2017quality}, basketball \citep{cervone2016multiresolution}, football \citep{yurko2020going}, golf \citep{broadie2012assessing}, hockey \citep{arsenault2024spatial}, soccer \citep{fernandez2021framework}, and tennis \citep{kovalchik2023player}. Foundational research about the mechanics of game play feeds better data into player projections and other downstream applications. Because of the magnitude of the data and the complex relationships between player movement and outcomes, these foundational models often favor machine learning approaches such as deep neural networks or tree-based methods with careful feature engineering. MLB and the National Basketball Association (NBA) have even introduced skeletal player-tracking data via pose estimation from markerless motion capture, presenting further possibilities and challenges for researchers in sports analytics.

  Despite the prominence of large-scale tracking data at the forefront of sports analytics, core concepts remain valuable for students learning about the field. Sports teams need to evaluate player talent by interpreting finite samples of performance against varying levels of competition. The former complication motivates regression to the mean, and the latter complication motivates the Bradley-Terry model \citep{bradley1952rank} and its many extensions. Hierarchical linear models combine both of these concepts into a single framework and have broad applications in sports \citep{casals2025reporting} because of the need to model players belonging to league populations. In sports analytics, researchers have several options for estimating multilevel models: Generalized linear mixed-effects models (GLMMs), Bayesian hierarchical linear regression, and ridge regression can all achieve similar outcomes. Instructors of sports analytics classes have the challenge and the opportunity to choose which of these approaches to show their students, and possibly how to convey the relationships between these models.

  Sports also lend themselves particularly well to Markov chains and their extensions, such as Markov reward processes and Markov decision processes (MDPs). The structures of games often align well with the concept of states and transitions between them. The game state might describe the information captured by the scoreboard and perhaps more granular information about what is happening in the game. \citet{baumer2023big} highlight win probability and the expected value of a game state as two of four big ideas in sports analytics (the two others being sports betting market data and team strength; see Bradley-Terry and its extensions). For sports well described as transitions between discrete events (e.g., baseball, football, volleyball), Markov models provide a path to estimating both win probability and state value.

  For sports with less descriptive stoppages of play (e.g., basketball, soccer), discrete states fail to capture the interesting dynamics of game play. For these sports, supervised learning techniques from machine learning provide a more feasible path to estimating win probability and state value. The introduction of player- and ball-tracking data has provided many other applications of statistical machine learning in other sports---for example, predicting the expected outcome of a baseball pitch based on its flight characteristics \citep{swartz2017quality}. Gradient boosting is a frequently useful algorithm in the sports analytics tool belt, although in this case sports is simply an application domain for the technique.

  Finally, we return to the three applications of sports analytics listed at the beginning of this section. Whereas player evaluation asks an observational question (how good is this player?), in-game strategy (how will our decision affect our win probability?) and player development (how will our intervention affect the player's performance?) tend to elicit causal questions. Because sports analytics almost always concerns itself with observational data, causal inference can help answer these research questions. At minimum, students stand to benefit from causal thinking (if not formal causal inference frameworks) so that they avoid the pitfall, for example, of concluding that football teams should attempt more rushes because that is correlated with winning. In this case, causality flows the opposite direction.

\subsection{Defining sports analytics as an area of study}

  Academic degree programs in sports analytics are a new phenomenon in the past decade. Syracuse University introduced the first undergraduate sports analytics major in 2017, followed by Rice University in 2022 and by the University of North Carolina at Charlotte and the University of Delaware in 2025. The University of Mississippi and Syracuse University launched online master's degrees in sports analytics, and numerous master's programs offer specializations in sports analytics. In 2026, four universities opened searches for tenure-track faculty with specific expertise in sports analytics (Iowa State University, University of Michigan, Purdue University, and UNC-Charlotte).

  The growing recognition of sports analytics as an academic field reflects that it is more than just another application of statistics and data science. At the beginning of this section, we described sports analytics, in its purest form, as the quantitative analysis of in-game sports data for measuring, predicting, and improving team and individual performance in competitions. In what follows, we draw distinctions between sports analytics and related fields while acknowledging that the dividing lines are sometimes blurred.
  
  Sports analytics is distinct from statistics (applied to sports). As illustrated by Bill James' influence on baseball, much of sports analytics is about asking good research questions, not just developing the statistical methods to answer them. Supporting team decision-making requires critical thinking about the consequences of violated modeling assumptions when bridging the gap from Model Land to decision-making in the real world \citep{thompson2022escape}. Success in a sports analytics career also presents distinct challenges in communication because decision-makers in leadership positions have traditionally come from non-academic backgrounds. The training and experiences of players, coaches, and scouts are very different from the training and experiences of data scientists, meaning that the data scientist often needs to communicate their perspectives and results to people with different worldviews.

  Sports analytics is distinct from sports science, exercise science, and performance science. Sports science and related fields tend to focus more on data collected outside of game context, pertaining to physical output rather than game outcomes. These can intersect with sports analytics, especially as technology avails more expressive in-game data at scale to sports analysts. For example, sports biomechanists traditionally researched small datasets painstakingly collected in laboratory environments, and computer vision is now providing in-game limb tracking data at scale, for which the analysis requires sophisticated data science skills. Effective research in this area demands collaboration between experts in sports analytics and experts in biomechanics.

  Sports analytics is distinct from data analysis in sport management. Sport management tends to focus less on in-game data and more on business outcomes, such as fan engagement and revenue generation. Whereas sports analytics focuses specifically on the competition on the field, sport management concerns itself more with the organizations and markets surrounding the competition on the field.
  

\section{Survey of classes}
\label{sec:survey}

Inspired by previous surveys on teaching Bayesian statistics \citep{dogucu2022current} and data visualization \citep{branson2025landscape}, we surveyed instructors to learn more about how sports analytics is currently taught at colleges and universities. We sent our survey directly to a convenience frame of known instructors, with reliance on snowball sampling to broaden submissions, as well as two relevant American Statistical Association email lists: (1) Section on Statistics in Sports and (2) Section on Statistics and Data Science Education. The collection protocol was approved by the Carnegie Mellon University Institutional Review Board (STUDY2026\_00000079). Overall, we received submissions on 38 courses from 31 unique schools with answers to questions spanning course context, instructor background/motivation, course structure/content, and challenges. The raw survey results, along with the code to generate all of the presented summaries and figures, are available on GitHub (\url{https://github.com/ryurko/teaching-sports-analytics}). Inspired by \cite{colando2024philosophy}, we also created a sports analytics course catalog (\url{https://ryurko.github.io/sports-analytics-pedagogy/}) linking to course syllabi and materials provided by instructors for public access.

\subsection{Course context}
\label{sec:survey-course-context}
\begin{figure}[!ht]
    \centering
    \includegraphics[width=0.75\linewidth]{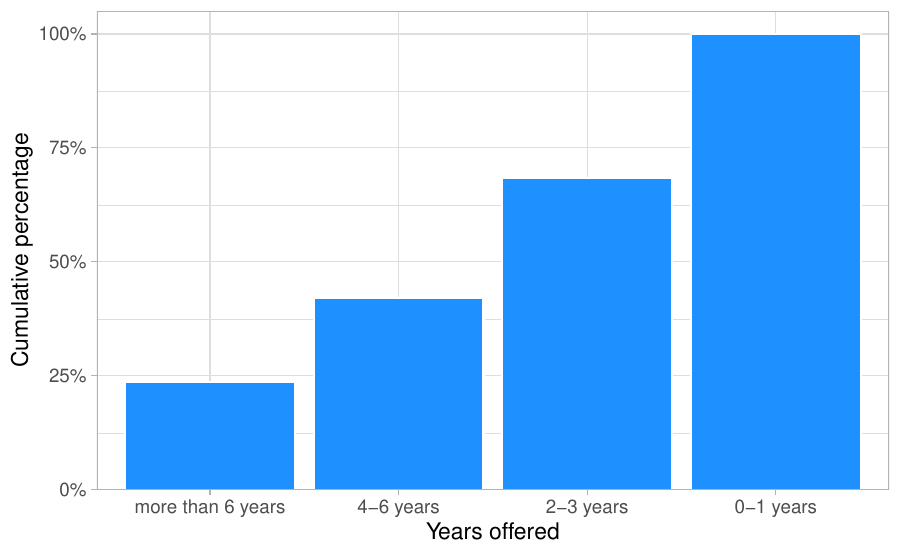}
    \caption{Distribution of how long courses have been offered at their home institutions. We express this distribution as a cumulative percentage over the number of years to visualize the growth in the number of sports analytics classes over time.}
    \label{fig:years_offered}
\end{figure}

\begin{figure}[!ht]
    \centering
    \includegraphics[width=0.75\linewidth]{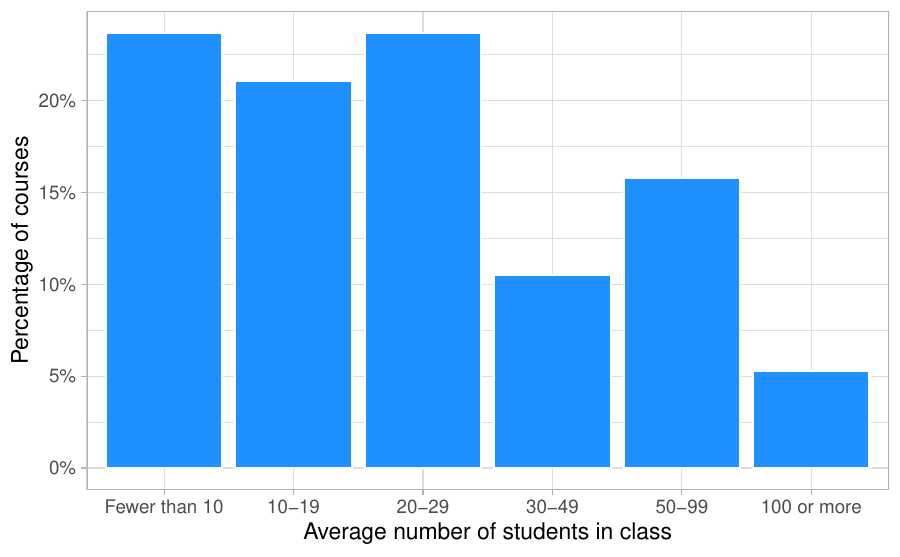}
    \caption{Distribution for the average number of students in each class.}
    \label{fig:class_size}
\end{figure}

To illustrate the recent growth in sports analytics courses, Figure \ref{fig:years_offered} displays the cumulative percentage of courses by the number of years each has been offered at its home institution. Only 9 (23.7\%) courses have been offered for more than six years; most have been introduced recently, with the pace of new offerings accelerating over that period. Our survey included 12 (31.6\%) courses offered in just the past year. Table \ref{tab:how_often} shows how often these courses are offered. Just over half are offered once a year. Some courses are offered every semester, but it is slightly more common for courses to be offered every other year or less frequently. Figure \ref{fig:class_size} displays the distribution of the average number of students in each class. Most courses are small, with 26 (68.4\%) having fewer than 30 students, though two courses have 100 or more students.

\begin{table}[!ht]
  \centering
  \caption{Distribution of cadence at which courses are offered at their home institutions.}
  \label{tab:how_often}
  \begin{tabular}{lr}
    \toprule
    \textbf{Cadence of course offering} & \textbf{Number of courses (\%)} \\
    \midrule
    Every semester                        & 7 (18.4\%)  \\
    Once a year                           & 20 (52.6\%) \\
    Every other year                      & 8 (21.1\%)  \\
    Less frequently than every other year & 3 (7.89\%)   \\
    \bottomrule
  \end{tabular}
\end{table}


\begin{figure}[!ht]
    \centering
    \includegraphics[width=0.75\linewidth]{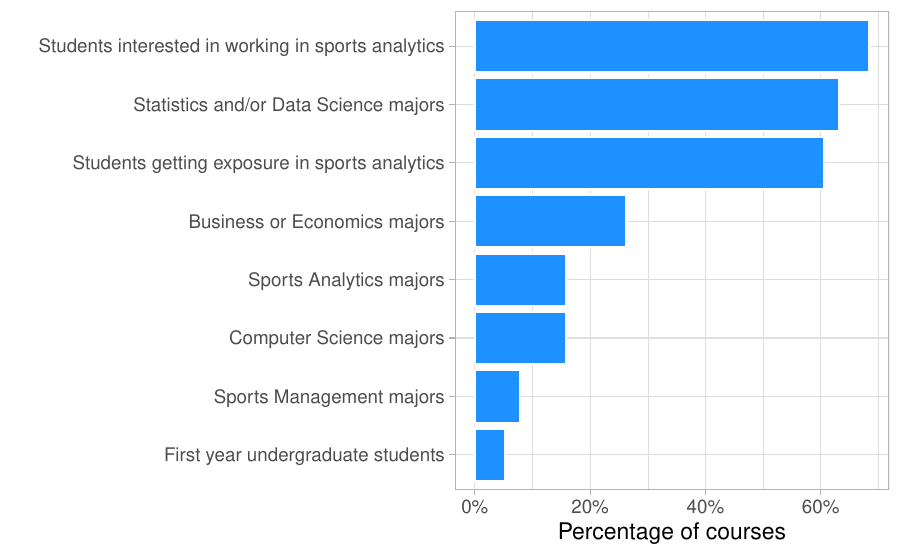}
    \caption{Percentage of sports analytics courses aimed at each listed target audience. Note that an instructor could select more than one option.}
    \label{fig:target_audience}
\end{figure}

We are also interested in understanding how many sports analytics courses are taught by statistics and data science departments, versus other departments such as mathematics or sports management. We observed 19 unique department names that span various subjects such as statistics, data science, mathematics, sport management, business analytics, and variants of these terms. We identified 20 (52.6\%) courses that were taught by statistics and/or data science departments based on identifying department names that included either ``stat'' or ``data sci'' in their name, similar to \cite{branson2025landscape}. Table \ref{tab:dept_level} displays the counts by course level and department type. The majority of courses (28, 73.7\%) were for undergraduates, with a slightly higher fraction (15, 53.6\%) taught by statistics and/or data science departments. Of the graduate-only courses (4, 10.5\%), they belonged more often to statistics and/or data science departments, while the cross-listed courses (6, 15.8\%) belonged more often to other types of departments. For additional context, Figure \ref{fig:target_audience} displays the instructor's target audience for the course (the instructor could select more than one option). The most common target audiences were ``students interested in working in sports analytics'' (26, 68.4\%), statistics and/or data science majors (24, 63.2\%), and ``students getting exposure in sports analytics'' (23, 60.5\%), which are not mutually exclusive.

\begin{table}[!htbp]
  \centering
  \caption{A breakdown of the 38 sports analytics courses by student level, and whether or not the course was taught by a statistics and/or data science department.}
  \label{tab:dept_level}
  \begin{tabular}{lccc}
    \toprule
    \textbf{Student level} & \textbf{Statistics \& Data Science} & \textbf{Other Departments} & \textbf{Total} \\
    \midrule
    Undergraduate only & 15 & 13 & 28 \\
    Graduate only      &  3 &  1 &  4 \\
    Both               &  2 &  4 &  6 \\
    \bottomrule
  \end{tabular}
\end{table}


\begin{figure}[!ht]
    \centering
    \includegraphics[width=0.75\linewidth]{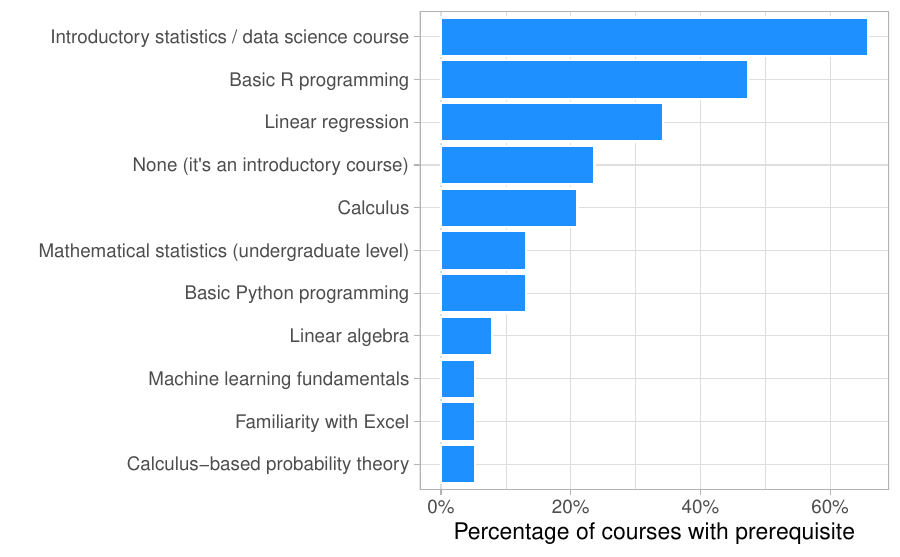}
    \caption{Percentage of sports analytics courses that require each prerequisite that were available to select from in our survey. Note that an instructor could select more than one option.}
    \label{fig:prereq}
\end{figure}

The variety of departments teaching sports analytics is also reflected in the prerequisites for the course. Figure \ref{fig:prereq} displays the number of courses that required different levels of prerequisites, spanning levels of technical background. The majority of courses (25, 65.8\%) required an introductory statistics or data science course while 9 courses (23.7\%) were themselves introductory without prerequisite. Prior experience with basic R programming was required in more courses (18, 47.4\%) compared to basic Python programming (5, 13.2\%) or familiarity with Excel (2, 5.26\%). Most courses did not require the survey's listed mathematics and theory prerequisites that are typically expected in an upper-level statistics course. Undergraduate-level mathematical statistics was considered a prerequisite in only 5 courses (13.2\%), with linear algebra (3, 7.89\%) and calculus-based probability theory (2, 5.26\%) required in even fewer courses. 

\subsection{Instructor background/motivation}
\label{sec:survey-instructor}

\begin{figure}[!ht]
    \centering
    \includegraphics[width=0.75\linewidth]{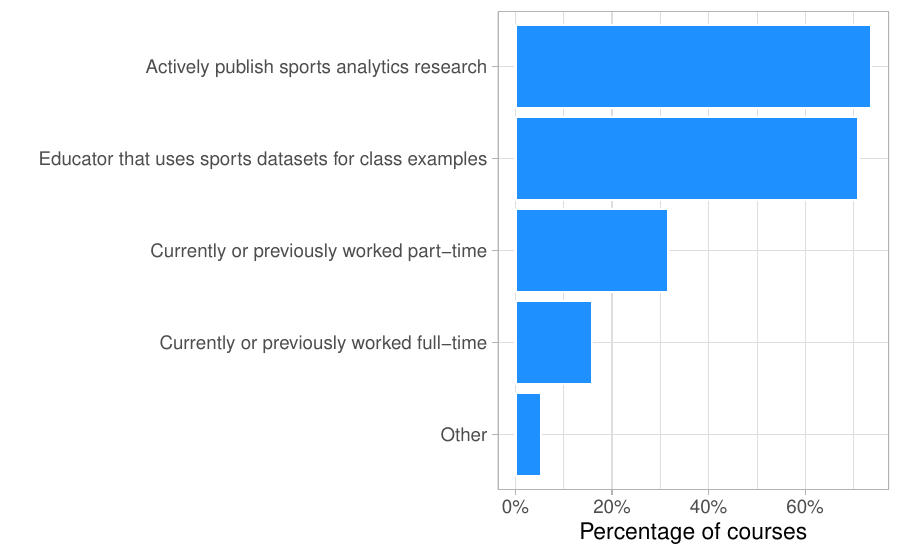}
    \caption{Percentage of sports analytics courses taught by an instructor with the considered background. Note that an instructor could select more than one option.}
    \label{fig:instr-back}
\end{figure}

The instructors of nearly all courses indicated that they were faculty (36, 94.7\%), with graduate students teaching the other two courses. Figure \ref{fig:instr-back} displays the breakdown of the instructors' backgrounds given the survey options. For most courses, the instructor identified as someone who actively publishes sports analytics research (28, 73.7\%) and/or uses sports datasets for class examples (27, 71.1\%). A smaller fraction (12, 31.6\%) of instructors indicated that they had previously worked part-time, interned or consulted in the sports industry (i.e., for a professional or collegiate team, media or vendor) with an even smaller portion (6, 15.8\%) having full-time experience. A single instructor indicated a 12-year experience as a high school football and baseball coach prior to teaching in college, while another indicated that they were a ``clinical athletic trainer and biomechanist by training'' tasked with running a sports analytics degree program.

\subsection{Course structure and content}
\label{sec:survey-structure-content}

We also asked instructors to pick which of the two categories  below most closely matched the primary purpose of their sports analytics course:
\begin{enumerate}
    \item A statistics or data science course using sports examples to teach core methods, or
    \item A sports analytics course focused on answering meaningful sports questions, with relevant methods taught to address those questions.
\end{enumerate}
The latter sports-first category was the most popular option, with 24 (63.2\%) courses compared to 9 (23.7\%) in the former category. Five courses were submitted as ``other'' with one indicating the course is ``a balance between both'' and another describing it as teaching a ``high level of math and stats in sports analytics.'' The three remaining others had unique focuses such as ``providing sport management students with statistical tools'', ``an introductory course to human performance'', and ``consulting with campus teams.''

Table \ref{tab:course_components} displays the breakdown of course components. Almost all classes contained lectures (36, 94.7\%), and a high fraction (26, 68.4\%) included student-led projects. Other popular components included labs (21, 55.3\%; i.e., in-class data analysis) and guest talks from industry professionals (21, 55.3\%). A smaller number of classes featured projects with school athletics (11, 28.9\%) or projects with external partners (6, 15.8\%; e.g., professional sports teams/leagues).

\begin{table}[!htbp]
  \centering
  \caption{Number (percentage) of sports analytics courses including each course component.}
  \label{tab:course_components}
  \begin{tabularx}{\textwidth}{X r}
    \toprule
    \textbf{Course Component} & \textbf{Number of courses (\%)} \\
    \midrule
    Lectures                                & 36 (94.7\%) \\
    Student-led projects                    & 26 (68.4\%) \\
    Guest talks from industry professionals & 21 (55.3\%) \\
    Labs                                    & 21 (55.3\%) \\
    Projects provided by instructor         & 12 (31.6\%) \\
    Projects with school athletics          & 11 (28.9\%) \\
    Discussion-based seminars               &  7 (18.4\%) \\
    Projects with external partners         &  6 (15.8\%) \\
    Other                                   &  1 (2.63\%) \\
    \bottomrule
  \end{tabularx}
\end{table}

\begin{figure}[!ht]
    \centering
    \includegraphics[width=\linewidth]{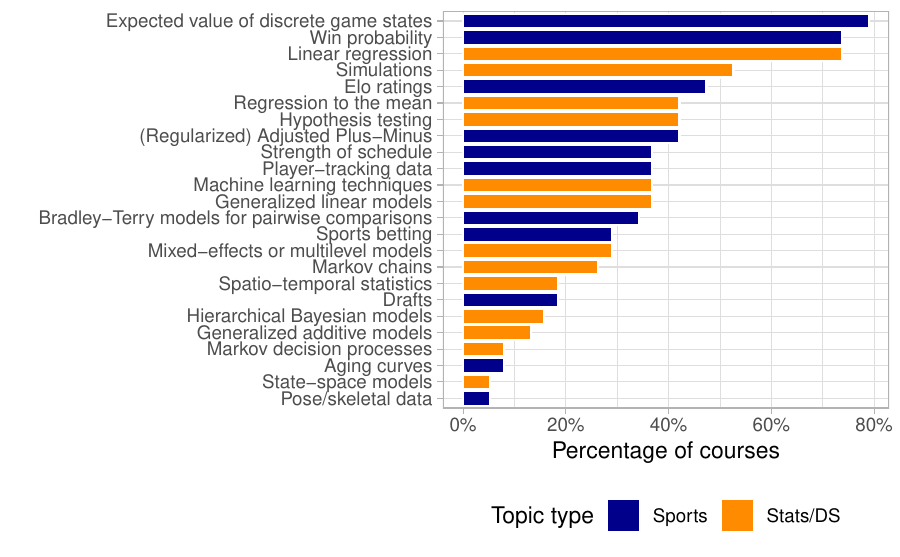}
    \caption{Percentage of sports analytics courses that cover each topic on the survey. Blue indicates specific sports analytics questions of interest, and orange indicates general statistics and data science methods.}
    \label{fig:topics}
\end{figure}

We asked survey respondents to indicate which topics their courses covered from a list spanning general statistics and data science methods, as well as specific sports analytics questions of interest. Figure \ref{fig:topics} displays the number of courses covering each topic. The most popular sports-specific topics were win probability and the expected value of discrete game states, two closely related concepts. The most popular general statistical method was linear regression. More advanced methodological topics such as mixed-effects/multilevel models, spatio-temporal statistics, and state-space models were covered less frequently, which is consistent with the prerequisites shown in Figure \ref{fig:prereq}.

\begin{figure}[!ht]
    \centering
    \includegraphics[width=0.75\linewidth]{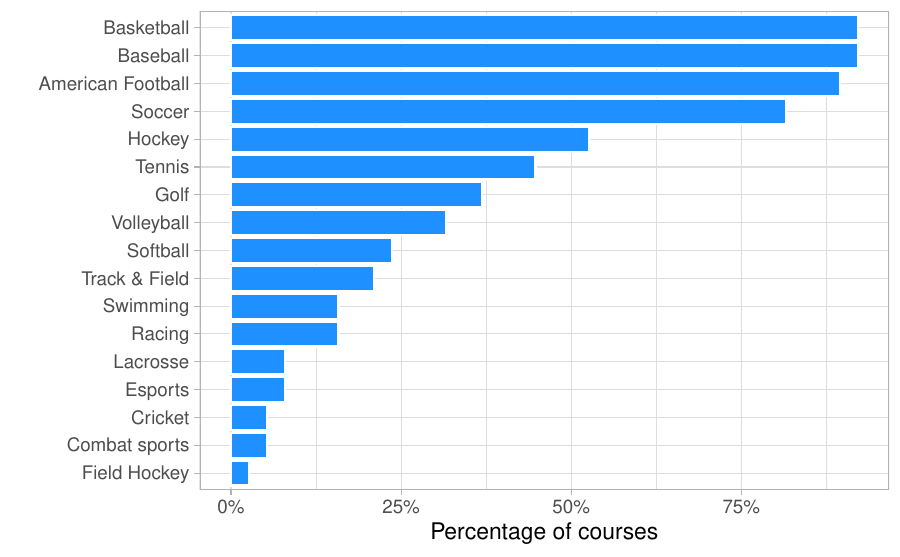}
    \caption{Percentage of sports analytics courses that feature the sport in the course (e.g., as examples, data sources, or case studies).}
    \label{fig:sports_distr}
\end{figure}

Figure \ref{fig:sports_distr} breaks down the sports that were used in the courses as examples, data sources, or case studies. Basketball, baseball, and American football were the most popular sports, followed by soccer. Write-in sports included rugby, Australian-rules football, cross country, and even board games. All but one course used publicly available sports data. Smaller fractions of courses used datasets from their institution's athletic programs (9, 23.7\%) or proprietary datasets provided by external partners (7, 18.4\%). One submission indicated the course used data that the instructor collected.

\begin{figure}[!ht]
    \centering
    \includegraphics[width=0.75\linewidth]{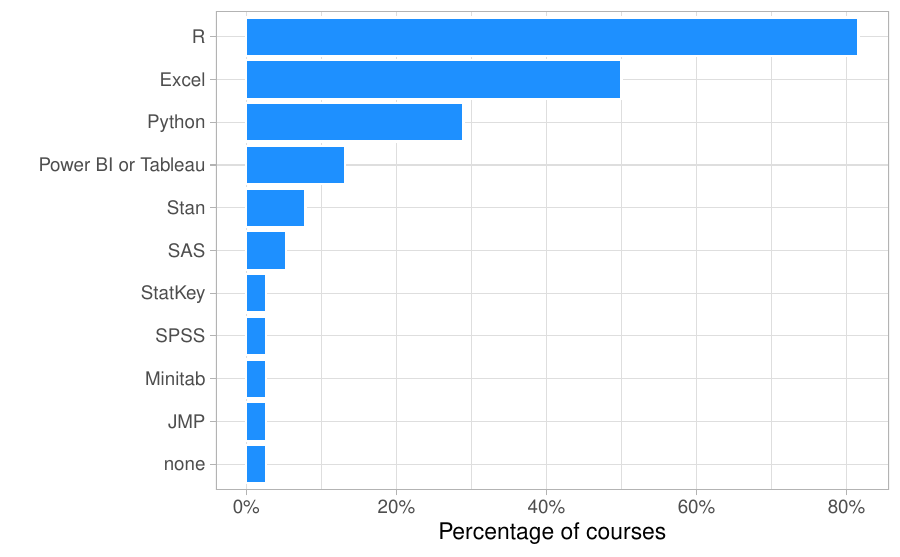}
    \caption{Percentage of sports analytics courses that used the listed programming language or software. Note that an instructor could select more than one option.}
    \label{fig:prog_lang}
\end{figure}

Figure \ref{fig:prog_lang} shows the percentage of courses which use different programming languages or software. The most popular choice was R (31, 81.6\%), followed by Excel (19, 50\%) and then by Python (11, 28.9\%). There were a number of languages/software choices used by only one or two courses, which may be driven by school and department preferences. For most courses (24, 63.2\%), instructors expected students to develop scripts to complete assignments. For smaller fractions of courses, instructors expected students to insert code into a terminal or notebook interface (7, 18.4\%) or expected no coding from students (6, 15.8\%). One course went the other direction, expecting students to develop software packages. 

\begin{figure}[!ht]
    \centering
    \includegraphics[width=0.75\linewidth]{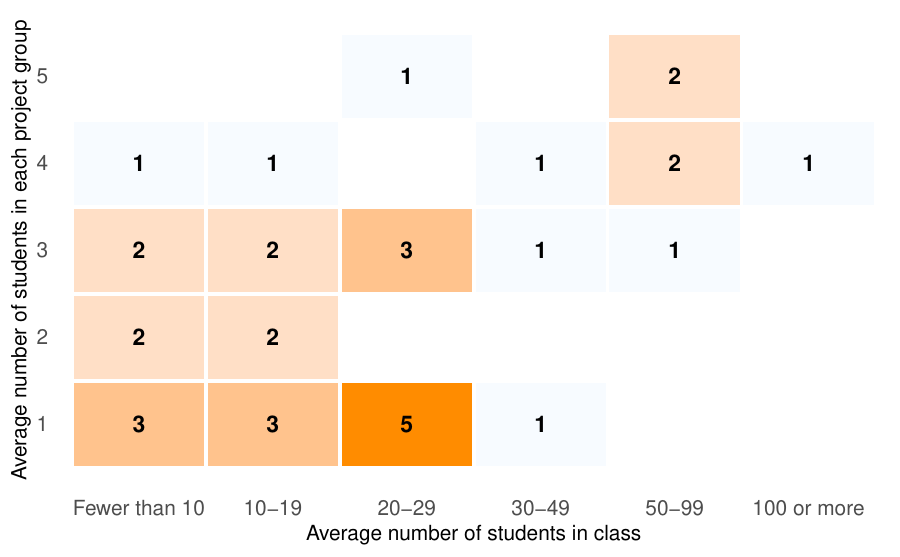}
    \caption{Joint distribution for the average number of students in each class (x-axis) and the average number of students in each project group (y-axis). Counts are displayed for each class-project size tile (higher counts are orange).}
    \label{fig:project_class_size}
\end{figure}

Table \ref{tab:assessment} shows the number of classes that used each mode of assessing student learning. Projects were the most popular mode of assessment, featured in 34 (89.5\%) courses. Among the courses with projects, most (22, 64.7\%) used groups rather than individual projects. Figure \ref{fig:project_class_size} displays the joint distribution of the size of the project groups (including individual projects) and the class size for the project courses. Individual projects were more popular for classes of 29 students and fewer, whereas larger classes more often assigned projects to groups of three or more.

\begin{table}[!htbp]
  \centering
  \caption{Number (percentage) of sports analytics courses using each assessment method.}
  \label{tab:assessment}
  \begin{tabularx}{\textwidth}{X r}
    \toprule
    \textbf{Assessment} & \textbf{Number of courses (\%)} \\
    \midrule
    Project                         & 34 (89.5\%) \\
    Homework assignments            & 28 (73.7\%) \\
    Attendance / participation      & 19 (50.0\%) \\
    In-class quizzes and/or exams   & 16 (42.1\%) \\
    In-class lab assignments        & 11 (28.9\%) \\
    Take-home quizzes and/or exams  &  5 (13.2\%) \\
    \bottomrule
  \end{tabularx}
\end{table}



\subsection{Challenges}
\label{sec:survey-challenges}

Table \ref{tab:challenges} summarizes the biggest challenges instructors reported, with a large majority (71.1\%) selecting ``students' varying levels of statistical or programming background.'' Several other challenges are not specific to sports analytics, such as designing assessments that fairly evaluate student learning or managing the amount of grading required. However, keeping course content up to date (15, 39.5\%) and engaging students primarily interested in sports but not analytics (11, 28.9\%) are challenges that are more unique to teaching sports analytics. The latter is of special interest, since sports analytics can serve as a pathway for exposing students to statistics and data science topics. Far fewer instructors (6, 15.8\%) reported difficulty engaging students primarily interested in analytics, but not sports.

\begin{table}[!htbp]
  \centering
  \caption{Number (percentage) of sports analytics courses listing each challenge as one of the biggest challenges facing their course.}
\label{tab:challenges}
  \begin{tabularx}{\textwidth}{X r}
    \toprule
    \textbf{Challenge} & \textbf{Number of courses (\%)} \\
    \midrule
    Students' varying levels of statistical or programming background          & 27 (71.1\%) \\
    Designing assessments that fairly evaluate student learning                & 19 (50.0\%) \\
    Keeping course content up to date                                          & 15 (39.5\%) \\
    Finding collaborations with athletics departments or teams                  & 14 (36.8\%)  \\
    Engaging students primarily interested in sports but not analytics & 11 (28.9\%) \\
    Lack of existing teaching materials or textbooks                            & 10 (26.3\%)  \\
    The amount of grading required                                             & 10 (26.3\%)  \\
    Finding datasets                                                           & 9 (23.7\%)  \\
    Engaging students primarily interested in analytics but not sports & 6 (15.8\%)  \\
    Access to guest speakers                                                   & 5 (13.2\%)   \\
    Low or inconsistent student enrollment                                     & 2 (5.26\%)   \\
    \bottomrule
  \end{tabularx}
\end{table}

\section{Lessons from teaching sports analytics}
\label{sec:lessons}

Given the challenges faced by educators in our survey (Table \ref{tab:challenges}), we provide recommendations in this section based on our own experiences spanning a combined 15 semesters of designing and teaching sports analytics courses across a range of prerequisite levels. While we believe these recommendations are useful for educators aspiring to teach a sports analytics course, we recognize that they are not a panacea for everything that instructors can potentially face. However, we believe these recommendations can help establish useful principles for designing and teaching sports analytics courses. 

\subsection{Handling varying levels of statistics or programming background} The most frequent challenge (noted in 71.1\% of responses) from the survey was students' varying levels of statistical or programming background.  When teaching a new class, it can be difficult to establish prerequisites because the class does not sit within an established sequence of courses. However, setting explicit prerequisites (and emphasizing them during the first week of class) allows instructors to assume a consistent baseline of preparation across students. To help instructors establish prerequisites, we have provided in Table \ref{tab:sports_analytics_matrix} a breakdown of sports analytics topics and appropriate levels for covering them, assuming different levels of prerequisites. These topics are motivated by the `big ideas' considered by \cite{baumer2023big}, with our additional inclusion of player evaluation and roster management, as well as a separate category for spatio-temporal tracking and pose data. We consider the latter category to be the most advanced topic currently in sports analytics, making it difficult to cover and teach in a course without any prerequisites. However, as we stressed before, the other sports analytics topics feature opportunities for instructors across the range of course levels. Table \ref{tab:sports_analytics_matrix} is not an exhaustive list of all such combinations of topics and methods but provides appropriate examples for instructors to consider in their courses. 

At some schools, establishing too-advanced prerequisites could lead to low enrollment numbers, so instructors may prefer to deal with the consequences of varying technical preparedness among students. This challenge is particularly relevant in sports analytics because the topic tends to attract two types of students: statistics-first students who are curious about sports and sports-first students who are curious about statistics. It can be difficult to present material that engages each type of student without leaving behind the other type of student. Erring on the side of keeping material accessible to all students risks boring some students.

For instructors dealing with varied levels of technical preparedness, one solution is to scope course content so that students can choose the level at which they engage with it. For example, when presenting new models in class, one idea is to explicitly present multiple layers of understanding. The first layer is being able to implement the model in R or Python and interpret the results. The second layer is being able to write down the mathematical specification of the model and explain its assumptions, as well as the purpose of each parameter. The third layer is understanding the mechanics of model estimation, which opens the door to extending the model to handle nuanced properties of the data. Depending on students' passions and career aspirations, they may prefer to target different layers of understanding. For instructors who include in-class coding exercises in their lesson plans, another idea is to provide bonus exercises for students who complete the core exercises before the rest of class. This presents the most advanced students with intellectually stimulating challenges instead of a boring wait for the class to catch up.

\begin{table}[!htbp]
  \centering
  \small
  \caption{Mapping sports analytics topics to statistics and data science methods across three different tiers of prerequisites: none, intro stats and data science, or advanced.}
  \label{tab:sports_analytics_matrix}
  \vspace{0.5em}
  \renewcommand{\arraystretch}{1.35}
  
  \begin{tabularx}{\textwidth}{@{} L{4.2cm} X X X @{}}
    \toprule
    \textbf{Sports Topic} & \textbf{No Prerequisites} & \textbf{Intro Stats and Data Science} & \textbf{Advanced} \\
    \midrule

    \textbf{Expected value of game states}  & 
    Counting outcomes, simple expected value calculations, lookup tables. & 
    Logistic regression, Monte Carlo simulations, Markov chains & 
    Markov decision processes (MDPs), generalized linear models (GLMs) \\
    \addlinespace
    
    \textbf{Player evaluation} & 
    Raw box-score totals, per-game averages, plus-minus. & 
    Linear regression, adjusted plus-minus, regression to the mean. & 
    Regularized Adjusted Plus-Minus (RAPM), mixed-effects or multilevel models, hierarchical Bayesian models. \\
    \addlinespace

    \textbf{Team strength}  & 
    Win-loss \%, score differential, Elo ratings. & 
    Hypothesis testing for home-field advantage, Bradley–Terry models for pairwise comparisons. & 
    Bayesian state-space models. \\
    \addlinespace

    \textbf{Roster management}  & 
    Draft/trade value charts, age vs. production scatterplots. & 
    Monte Carlo draft simulations, non-linear regression curves for peak aging. & 
    ML for prospect projections, survival analysis for career longevity. \\
    \addlinespace

    \textbf{Sports betting}  & 
    Converting moneyline/spread odds, calculating implied probabilities. & 
    Hypothesis testing for underdog/favorite bias, simulating betting strategies. & 
    Bayesian models for decision making, predictive ML forecasts. \\
    \addlinespace

    \textbf{Spatio-temporal tracking and pose data} & 
    -  & 
    Heatmaps, shot charts, distance/speed summary stats, Spatial point patterns & 
    Generalized additive models (GAMs) for shot probability, state-space models, machine learning (ML) models of in-play outcomes. \\
    \addlinespace

    \bottomrule
  \end{tabularx}
\end{table}

\subsection{Engaging students} Related to the challenge of varying levels of student technical preparedness, some survey respondents found challenges engaging students primarily interested in sports but not analytics (28.9\%) or engaging students primarily interested in analytics not sports (15.8\%). In our collective experience teaching sports analytics, we have picked up on a few tricks for the former problem. It can be helpful to lean into the sports theme for ancillary features of the class. One of the authors divides students into teams (named after pro sports teams) and maintains a question scoreboard during lectures to encourage students to ask more questions. The winning team gets small notebook stickers, inspired by the helmet stickers awarded for big plays and other achievements in college football. Relatedly, another author holds a class competition with peer voting to determine the best oral presentation, which comes with a small extra credit reward. Kaggle-style prediction contests are another idea for motivating and engaging students.

Sports analytics lends itself naturally to active learning, which has been shown to improve student performance in STEM courses \citep{freeman2014active, carver2016guidelines}. One of the authors splits each class session, lecturing on new concepts for the first half and inviting students to analyze real data in the second half. For example, a lecture might introduce adjusted plus-minus, after which students fit
the model themselves and investigate why Paige Bueckers had a very low raw plus-minus during her 2025 Rookie of the Year season but a much higher adjusted plus-minus. Students work through the method just introduced while the instructor and TA circulate to answer questions. Discussion questions asked throughout the session also give students practice communicating new ideas. 

Experiential learning extends active learning beyond the classroom by connecting technical concepts with real-world applications. Similarly to other survey responses, one author runs a course in which students collaborate directly with the university athletics department on projects. This includes capstone projects to address research questions posed by administrators and the coaching staff, as well as weekly responsibilities such as generating reports on upcoming opponents. Importantly, structuring these partnerships through formal course credit ensures that students gain valuable hands-on experience for their resume without being subjected to unpaid labor. Beyond campus partnerships, educators can leverage prominent industry competitions, such as the NFL Big Data Bowl or Kaggle-style prediction contests, to motivate semester-long projects for students to build into their portfolio. 

A powerful aspect of sports as a subject of study is that they are unfolding in real time, touching students' lives outside of the classroom. To engage sports-first students, it helps to use current data to illustrate the methods covered in class. Table \ref{tab:r_packages} provides our recommended R packages for downloading publicly available data from different sports. We also encourage educators to explore the actively-maintained CRAN Task View on Sports Analytics \citep{baumer2026cran}, as well as the SCORE Network data repository (discussed later). Keeping the data timely invites sports-first students to participate more in class discussions by sharing their thoughts about the teams and players who are the subjects of analysis. Awareness of big events on the sports calendar---such as the Super Bowl, March Madness, and the World Series---can help instructors choose lecture and assignment themes that relate to things already occupying the mental bandwidth of many students.

\begin{table}
    \centering
        \caption{Recommended R packages for downloading present-day, publicly available sports data.}
    \begin{tabular}{c|cc}
        Sport       & R Package(s)          & Leagues Covered\\
        \hline  
        Baseball    & sabRmetrics           & MLB\\
        Basketball  & hoopR, wehoop         & NBA, WNBA, NCAA\\
        Cricket & cricketdata & World Cup, IPL, more \\
        Football    & nflfastR, cfbfastR    & NFL, NCAA\\
        Golf        & golffastr & PGA, LIV, LPGA, more\\
        Hockey      & nhlscraper, fastRhockey & NHL, PWHL \\
        Motorsport  & f1dataR               & Formula 1\\
        Soccer      & itscalledsoccer       & MLS, NWSL\\
        Softball & softballR & NCAA \\
        Volleyball  & rvolleydata, ncaavolleyballr
           & MLV, LOVB, NCAA\\
    \end{tabular}
    \label{tab:r_packages}
\end{table}

Major storylines and controversies in sports can inspire \textit{ad hoc} lesson plans that captivate students. For example, one author capitalized on Caitlin Clark's historic record-breaking scoring stretch during her senior year at Iowa in 2024 to teach a lesson on the beta-binomial distribution in real time that spring. Another excellent opportunity came when former NFL analytics coach Ryan Paganetti posted a claim on Twitter that the New England Patriots gained an advantage at home over their opponents by displaying a reverse-perspective video feed of the field goal posts on the video screen behind the actual posts when opponents attempted field goals. The claim, which was debunked statistically \citep{wyner2026patriots}, provided a good case study for statistical analysis and critical thinking about claims reported in the news.

Finally, we emphasize the importance of deliberate thought when choosing which sports to use as examples when illustrating statistical models in class. The authors have observed that basketball and football tend to be the most popular sports among students enrolled in sports analytics classes. However, covering a diverse array of sports can help engage students who might be passionate about other sports. For example, one author has taught student-athletes who are curious about how to work with data in their own sports, such as swimming or track and field. There is a tradeoff between engaging the most students with each example and making all students feel their interests are represented in the material. We recommend surveying students at the beginning of the course to identify sports of interest because every group of students is different.

\subsection{Keeping up to date in sports analytics}

The third-most cited challenge (39.5\% of responses) in the survey was keeping course content up to date. Part of keeping content up to date is using the latest data from the sports being played while the course is in session, which we mentioned in the previous section as a way to improve student engagement. For this we recommend the R packages listed in Table \ref{tab:r_packages}. Another aspect of keeping content up to date is staying apprised of the latest developments in sports analytics data availability and cutting-edge methods. For this, we recommend the sports analytics conferences listed in Table \ref{tab:conferences}.  We also recommend the \textit{Wharton Moneyball Podcast} which features conversations between University of Pennsylvania faculty on hot-button sports topics as well as interviews with practitioners and researchers working on cutting edge sports analytics problems.

\begin{table}[]
\caption{A collection of notable sports analytics conferences in North America, ordered by their first year. For each conference we list the month and the location of the most recently announced edition of the event. We emphasize sport-specific conferences and virtual conferences with bold text.}
    \centering
    \begin{tabular}{l|lll}
        Conference & First Year & Month & Location\\
        \hline
        MIT Sloan Sports Analytics Conference               & 2007 & February & Boston, MA\\
        New England Symposium on Statistics in Sports       & 2007 & September & Cambridge, MA\\
        Saberseminar (\textbf{Baseball})                    & 2011 & August & Chicago, IL\\
        SABR Analytics Conference (\textbf{Baseball})       & 2012 & March & Phoenix, AZ\\
        Cascadia Symposium on Statistics in Sports          & 2016 & September & Vancouver, Canada\\
        Midwest Sports Analytics Meeting                    & 2016 & November & \textbf{Virtual}\\
        Carnegie Mellon Sports Analytics Conference         & 2017 & October & Pittsburgh, PA\\
        Connecticut Sports Analytics Symposium              & 2019 & April & Storrs, CT\\
        Ohio State Sports Analytics Conference              & 2020 & April & Columbus, OH\\
        ITAM Sports Analytics Conference                    & 2023 & November & Mexico City, Mexico\\
        Rice American \textbf{Soccer} Insights Summit       & 2025 & March & Houston, TX\\
        Ontario Universities Sports Analytics Conference    & 2025 & March & Toronto, Canada\\
        \textbf{Football} Analytics Symposium at Texas A\&M & 2026 & November & College Station, TX\\
    \end{tabular}
    \label{tab:conferences}
\end{table}

Conferences are particularly important in sports analytics because many students work on projects that culminate in conference presentations rather than journal publications, and these conferences attract significant attention from industry professionals. In addition to seeing the latest public work in sports analytics, these conferences also present the opportunity to network with data scientists employed by professional sports teams. In the context of one-on-one conversations at conferences like these, we have found team staff to be open to connecting and sharing their experiences in the professional ranks. This can also be a source for recruiting guest speakers, which we discuss later in more detail.

Finally, we highlight three specialized journals to watch for readers who want to stay up to date on the field of sports analytics. The \textit{Journal of Quantitative Analysis in Sports}, launched in 2005, is an official journal of the American Statistical Association with a focus on novel interdisciplinary methodology. The \textit{Journal of Sports Analytics}, launched in 2015, prioritizes practical applications of interest to industry practitioners. The \textit{Journal of Statistics and Data Science in Sports}, launched in 2026, is the first Diamond Open Access (free to publish and free to read) journal for the sports analytics community.

\subsection{Finding collaborations with athletics}
We previously discussed that partnering with the institution's athletics department and teams provides an opportunity for experiential learning, but over a third of our survey respondents indicated that finding collaborations with athletics was a challenge (36.8\% of responses). One author of this manuscript runs a lab-based course at a university with a Division III athletics program. This author benefited from a direct relationship established by a professor in their statistics \& data science department with the university's athletics director. From this, the author formed relationships with various coaching staff and scheduled meetings to discuss opportunities for students. Additionally, student-athletes brought their own sports analytics questions to the author which helped deepen the relationship between faculty and coaches. The NFL's Big Data Bowl also provided motivation to engage with the coaching staff of the author's football team, where a ``coaching-track'' submission encouraged collaboration with football coaches.

Forming relationships and connections between faculty and athletics will vary from person-to-person and institution. The collaboration described in the previous paragraph may not be possible everywhere, in particular at schools with elite Division I athletics where coaches could be inaccessible. On the other hand, another author of this manuscript teaches at a Division I university and has found collaboration with athletics to be relatively easy, with teams providing datasets for students' final projects and opportunities for students to present their results. Multiple athletics teams at this institution employ full-time data analysts, so the interest in analytics and the infrastructure to support it already existed. This suggests that access depends more on the specific institution and relationships than on division level alone. One survey respondent teaches a lab-based course at a university with highly ranked Division I teams across a variety of sports. When prompted on the survey for advice on teaching sports analytics, they recommended that instructors ``start small'' and emphasized that the students' work should be ``actionable, well-communicated analysis rather than academic exercises'' with communication a ``core, graded skill, not an afterthought.'' Notably, this respondent also indicated that finding collaborations with athletics was a challenge for them as well. 

\subsection{Fairly evaluating student learning}

Another common challenge concerns fairly evaluating student learning (noted in 50\% of responses) while managing the amount of grading required (noted in 26.3\% of responses). Because AI tools can now solve most homework problems, which typically target the lower levels of Bloom’s taxonomy \citep{bloom1956handbook} (remembering, understanding, and applying methods), we recommend completion-based grading for homework, using it primarily as a tool to check participation and engagement rather than to assess understanding. Projects, on the other hand, are harder for students to complete using AI tools than standard homework problems, because they require the higher-order skills of analyzing data, evaluating modeling choices, and creating original work. They also have the added benefit of giving students work they can showcase on their resume and in future job interviews. While most surveyed instructors (89.5\%) have used projects in their courses, many (42.1\%) are now incorporating some in-class quizzes and/or exam-based assessment as well. A challenge with this shift is the lack of readily available exam materials for sports analytics, unlike the well-established repositories of exam questions available for traditional statistics courses, a consequence of the broader shortage of sports analytics teaching materials and textbooks.

We recommend combining these formats to balance grading efficiency with depth of assessment: in-class quizzes or exams using pencil and paper are the most AI-proof format. Multiple-choice or numeric-response questions allow for fast grading, making them well suited to checking basic competency at the remember, understand and apply levels. The more time-intensive grading of projects can be reserved for establishing deeper understanding at the analyze, evaluate and create levels. While in-class quizzes or exams do not reflect how students would conduct research or work in industry and are not well-suited to testing these higher order skills, they ensure a baseline level of individual understanding that complements the depth projects provide.

Among surveyed instructors, the most common project group size was three students. Group size involves a natural trade-off with grading load, which depends heavily on class size. Smaller groups tend to require more engagement from each student, but in larger classes they may not be feasible because they multiply the number of projects to grade.

Randomly assigning students to groups based on shared sport interest can be a useful approach because it keeps students invested in the subject matter while mirroring real-world work environments, where analysts rarely choose their colleagues but share a common focus. Scaffolding course projects using multiple checkpoints with instructor feedback throughout the term ensures that projects are well scoped and feasible and that students access their data early. Final projects are also a key opportunity to teach communication. Written reports and presentations are the typical ways to do this, but there are other creative options as well. For example, in one author's course, students completed a public sharing component, such as a social media post or blog post about their project, to gain experience communicating their findings to a broader audience.

\subsection{Guest speakers}

Bringing in guest speakers is an excellent way to inspire students by giving them a window into what the job actually looks like day-to-day, while also exposing them to the challenges the field tackles, the real-world communication demands of the job, how organizations are structured, and the details of the hiring process. Guest speakers also give students the opportunity to ask questions of someone doing the work directly. The majority of survey respondents (55.3\%) indicated that guest lectures are a component of their sports analytics course. We recommend inviting speakers from a range of sports and organization types, since the work looks very different across contexts. For example, a speaker from soccer, where analytics adoption is still limited, would provide a different perspective than would a speaker from baseball, where front offices run large, established analytics departments. We recommend 2–4 guest speakers per course. Beyond this range, time is lost that could go toward teaching more rigorous concepts, and speakers begin to repeat similar points. This range keeps guest visits to a small share of total class time: a semester typically includes roughly 30 to 45 meetings (for courses meeting two or three times a week, respectively), so even 4 guest speakers use less than 15\% of available class sessions.

\subsection{Choice of programming language}

In our survey, R was far more popular than Python, which is unsurprising because we relied primarily on communication channels between statisticians to disseminate the survey. A survey of computer scientists would lean more toward Python. All three authors of this manuscript use R in their classes. However, all three of us have thought about transitioning to Python.

Based on conversations with industry professionals, the authors are aware of at least three MLB teams that have transitioned or are currently transitioning their data science tech stack from R to Python. As a general rule, Python is faster for computation, particularly data wrangling. We believe this reflects the need for collaboration with software engineers when putting models into production, as well as the growing prevalence of deep learning in sports analytics. The growing importance of Bayesian modeling in sports has teams turning to Python implementations such as PyMC and NumPyro. Our perception is that soccer analytics has always had a stronger Python influence because of attention paid to the world's game by computer scientists.

However, other conversations with industry professionals suggest that R is very popular within the NBA. The primary argument in favor of R is that novel statistical models authored by statisticians are more often available in R implementations than in Python. For example, Python lacked a mature implementation of generalized linear mixed-effects models for many years. Recent developments in AI may change the importance, or lack thereof, of the particular language considered moving forward.

\subsection{Finding datasets, teaching materials or textbooks}

Nearly a quarter of the survey respondents indicated that finding datasets was a challenge (23.7\% of respondents). There are a wide variety of open-source resources that educators can use to access data across a variety of sports, such as the previously mentioned R packages in Table \ref{tab:r_packages} and the CRAN Task View on Sports Analytics \citep{baumer2026cran}. The ``SportsDataverse'' initiative also includes a variety of packages in both R and Python for accessing publicly available sports data \citep{sportsdataverse}.

The National Science Foundation–funded Sports Content for Outreach, Research, and Education (SCORE) Network\footnote{\url{https://scorenetwork.org/}} maintains a ``Sports Data Repository''\footnote{\url{https://data.scorenetwork.org/}} analogous to the UC Irvine Machine Learning Repository. The SCORE Network Data Repository hosts datasets across a variety of sports for use in statistics and data science education, and allows users to explore datasets by sport in addition to statistics and data science topics. To help address the challenge regarding the lack of existing teaching materials (26.3\% of respondents), the SCORE Network also includes a repository of peer-reviewed educational modules that are designed to teach one or more statistics or data science concepts through real sports contexts and datasets. Currently, the SCORE Network modules are more closely aligned with statistics or data science courses that use sports examples to teach core methods in introductory courses.

Existing textbooks generally fall into one of three categories:
\begin{enumerate}
    \item sport-specific treatments \citep{zuccolotto2020basketball, eager2023football, albert2024analyzing, beggs2024soccer}
    \item books organized by sport that introduce statistical methods in the context of each specific sport \citep{winston2022mathletics, elmore2024sports}
    \item books that teach general statistics methods using sports data for illustration \citep{severini2020analytic}
\end{enumerate}

\cite{albert2017handbook} is also a useful resource considered by the authors, but is nearly a decade old and is not constructed as a textbook for classes, but rather a collection of relevant sports analytics research vignettes. To help fill this gap, all three authors of this manuscript are actively working on their own textbooks spanning undergraduate- to graduate-level sports analytics courses.

\subsection{Rigor in the age of AI}

Although AI was not specifically listed as a challenge in our survey, we believe it is necessary to provide some commentary on handling the growing use of AI in designing and teaching a sports analytics course. The use of AI has undoubtedly made it easier for students to produce front-facing dashboards, applications, and reports which are essential for communicating with non-technical audiences in sports. AI has also made it easier and faster to implement statistical techniques, ranging in complexity from the computation of summary statistics to the fitting of machine learning models. But productivity may not reflect understanding.

In response to this, the authors endorse placing a greater emphasis on teaching rigorous modeling, by which we mean the foundations and underpinnings of methodology rather than the execution of code. As an example, our focus should not be on teaching code to fit XGBoost models \citep{chen2016xgboost} but rather on the methodological underpinnings of gradient boosted trees for students to understand when and why they may or may not be appropriate for a particular problem. This should help place greater emphasis on the questions of interest and reinforce careful critical thinking about appropriate approaches when tackling new problems. \cite{powers2026swinging} illustrates the importance of such statistical thinking when working with newly released bat-tracking data in baseball. At a surface level, the raw data would indicate that swinging faster and longer was associated with better contact, but this ignored understanding how the data were generated and relevant confounding that can affect reported conclusions. 

A shift toward greater rigor should impact concepts taught in sports analytics courses. For example, the Elo rating system is very popular in online sports analytics discourse and in our survey (see Figure \ref{fig:topics}), owing in part to the simplicity of the algorithm. Understanding the precise mechanics of the Elo rating system requires no prior knowledge of introductory statistics or probability \citep{yurko2025elo}. However, this reflects theoretical shortcomings of the algorithm in that it has no explicit estimand, and its underlying assumptions are unclear. Statisticians teaching sports analytics have the opportunity to communicate how better-motivated approaches, such as the Bradley-Terry model, yield tangibly better results. The authors would welcome this influence on sports analytics discourse.

\vspace{3mm}



\section{Discussion}
\label{sec:discussion}

Sports analytics is a growing field with an increasing number of professional and collegiate sports teams, sports technology vendors, and media organizations hiring individuals with appropriate skill-sets. This has led to the rise of sports analytics courses and degree programs to meet this need. However, the literature on sports analytics pedagogy has been limited. To give guidance on teaching sports analytics, we have made three contributions.

First, we provided an overview of sports analytics as a discipline for educators. We show that sports analytics has a deep history within the field of statistics, from early operations research on baseball and football strategy, to shrinkage estimation of batting averages, to modern player-tracking data that increasingly draws on artificial intelligence and machine learning methods. We also argued that sports analytics is more than applied statistics with sports as the application domain. Central to this discipline are asking good research questions that support decision-making and communicating results to audiences from very different backgrounds.

Second, we conducted a survey of sports analytics instructors and characterized the current landscape of courses. Our survey of 38 sports analytics courses across 31 schools indicates that sports analytics education is growing rapidly, but there are many challenges and differences across courses. About a third of courses have been offered for only a year, highlighting how new the field is. We recognize that there are limitations to our survey. First, there are likely more sports analytics courses that are taught in colleges and universities that are not captured by our survey. We relied on known contacts, snowball-sampling, and statistics-focused email lists, which may bias the reporting of our results from a more general sports analytics education. The three authors of this manuscript are all trained statisticians with contacts that represent the field of statistics and data science more so than other areas such as computer science or kinesiology. This likely explains, for example, the strong preference for R over Python among respondents. Additionally, there are aspects of course design, such as the ordering of topics and how individual topics are taught, that our survey did not cover. As the number of sports analytics courses grows, we will continue to maintain and take submissions by instructors who wish to share their materials publicly on our sports analytics course catalog (\url{https://ryurko.github.io/sports-analytics-pedagogy/}).

Third, we provided recommendations for the challenges faced by instructors in our survey based on our personal experiences as sports analytics educators. These included strategies for handling students' varying levels of technical background, engaging both sports-first and statistics-first students, keeping content up to date, building collaborations with athletics, designing fair assessments and group projects, and finding datasets and teaching materials.

Looking ahead, we expect sports analytics education to face a growing gap between what is taught in the classroom and what is practiced in industry. Spatio-temporal tracking data and, more recently, skeletal pose data are at the forefront of the field, yet these topics were among the least covered in our survey, which is unsurprising given that most courses have only introductory prerequisites. As these data become more widely available, instructors will need to decide how much of this advanced material to incorporate and at what level. We see an opportunity for advanced and graduate-level sports analytics courses that build on the foundational topics, such as win probability, expected value of game states, and player evaluation, that are already widely taught. Relatedly, the field's growing use of Python, deep learning, and Bayesian modeling suggests that instructors may need to revisit their choice of programming language and methods over time.

We also expect generative AI to continue shaping how sports analytics is taught and assessed. As discussed in Section~\ref{sec:lessons}, AI tools can now complete many standard homework problems, which pushes instructors toward projects and in-class assessments that target higher-order skills. Sports analytics may be well positioned for this shift, since the skills that distinguish strong sports analysts, such as asking good questions, critically evaluating modeling choices, and communicating findings to decision-makers, are those that are the hardest to outsource to AI.

Finally, we emphasize that the value of sports analytics courses extends well beyond preparing students for careers in sports. The majority of students who take these courses will not go on to work in the sports industry, but the skills they develop, including working with messy real-world data, building and evaluating models, thinking causally, and communicating results, transfer directly to other fields. One of the greatest benefits of sports analytics is that it motivates students to learn statistics. Many students find that the best way to learn a method is to apply it to a problem they are passionate about, and for many students that problem is sports. In this way, sports analytics can serve as a pathway into statistics and data science for students who might not otherwise pursue these fields. And because of the importance of communication in sports analytics (see Section \ref{sec:sa-overview}), the field offers a fertile training ground for the verbal and written communication learning outcomes recommended by the GAISE Report \citep{carver2016guidelines}.

As sports analytics courses and degree programs continue to grow, we believe the field would benefit from its own GAISE-like guidelines for sports analytics curricula. This paper offers a first step by characterizing the current landscape and sharing recommendations, but there is an opportunity for leadership from educators and practitioners actively involved in this space to establish shared learning outcomes and best practices. We hope this work encourages more instructors to consider offering sports analytics courses at their own institutions.

\bibliographystyle{plainnat}
\bibliography{references}

\end{document}